\documentclass{iopjournal}
\makeatletter
\renewcommand{\articletype}[1]{}
\makeatother
\usepackage{amsmath,amssymb}
\usepackage{booktabs}
\usepackage{tabularx}
\usepackage{array}
\usepackage[numbers,sort&compress]{natbib}
\usepackage{doi}

\newcommand{\VBM}{\mathrm{VBM}}
\newcommand{\CBM}{\mathrm{CBM}}
\newcommand{\optimg}[3]{\IfFileExists{#2}{\includegraphics[width=#1]{#2}}{\fbox{\parbox[c][2.6cm][c]{\dimexpr #1-2\fboxsep-0.8pt\relax}{\centering\scriptsize\textcolor{red}{#3}}}}}

\begin{document}

\articletype{Paper}

\title{Electronic crossovers in configuration coordinate diagrams for nonradiative capture: four point defects in sp-bonded semiconductors}

\author{Thi Ngoc Huyen Vu\orcid{0009-0005-9628-5956}}

\affil{Institute for Materials Research, Tohoku University, Sendai 980-8577, Japan}

\email{vu.thi.ngoc.huyen.b6@tohoku.ac.jp}


\begin{abstract}
First-principles calculations of nonradiative carrier capture commonly rely on one-dimensional configuration coordinate diagrams (CCDs), built from the potential energy surfaces (PESs) of the initial, free-carrier configuration and the final, carrier-trapped configuration. 
At the crossing of the two PESs the two configurations have the same energy, and, ideally, the Kohn--Sham (KS) level of the trapped carrier reaches the band edge. Near this point the carrier can therefore move to a band-edge state, or to another state that has become lower in energy, and its electronic state changes. This change is called an \emph{electronic crossover}. 
Which crossover occurs, and how it can be recognized, has not been discussed in detail. 
Here, we identify and name four kinds of electronic crossover in defects in sp-bonded semiconductors, using hybrid density functional calculations. In the Si$_\mathrm{Ga}$ DX center in GaAs the electrons move from the localized DX orbital to a delocalized conduction-band-like state; in the P vacancy in NaP the electron pair of a stretched bond changes from a spin-paired to a spin-polarized state; in the trivacancy V$_3$ in Si the electron moves from a localized orbital to an equivalent orbital; and in Be$_\mathrm{Ga}$ in GaN the hole moves from a localized polaron to a shallow bound state. Depending on where another state becomes lower in energy than the carrier-trapped state, the crossover occurs before, at or after the CCD crossing.
By examining the KS level, the orbital and spin densities and the local magnetic moments of the carrier-trapped state at every CCD point, we can determine the point at which the electronic crossover begins. Once this point is known, the crossing is read directly from the points before the crossover, extrapolated from them, or obtained from a calculation that keeps the carrier in its state, such as a spin-restricted or a constrained-occupation ($\Delta$SCF) calculation.
Understanding what actually happens at the crossing is of fundamental interest, and it also guides the choices made in the subsequent steps of a capture calculation.
\end{abstract}

\section{Introduction}\label{sec:intro}

The efficiency and reliability of semiconductor devices, including light-emitting diodes, lasers, solar cells, and wide-band-gap power electronics, can be limited by carrier capture at deep defects. These defects capture electrons and holes, and the released electronic energy is dissipated into lattice vibrations rather than emitted as photons. This nonradiative process is described by multiphonon emission mediated by electron--phonon coupling~\cite{HuangRhys1950,LangHenry1975,Henry1977PRB} and underlies Shockley--Read--Hall recombination and carrier trapping~\cite{Shockley1952,Hall1952}. 

The one-dimensional configuration coordinate (1D-CC) approximation makes the many-dimensional vibrational problem tractable by mapping the lattice distortion onto a single mass-weighted coordinate $Q$ that connects the equilibrium structures of the two charge states~\cite{Alkauskas2012PRL,Alkauskas2014PRB}. 
The 1D-CC approach~\cite{Alkauskas2014PRB,Zhang2024JAP} has become the most widely used first-principles route to capture coefficients, although formalisms that include all phonon modes have also been proposed and compared with it~\cite{Shi2015PRB}. The procedure has been made available in open-source implementations: \textsc{Nonrad}~\cite{Alkauskas2021Nonrad} uses harmonic potential energy surfaces, and CarrierCapture.jl~\cite{Kim2020JOSS} extends the approach to anharmonic curves~\cite{Kim2019}.
For each charge state a potential energy surface (PES) $E(Q)$, which in the one-dimensional model is a curve, is computed from density functional theory (DFT) calculations at fixed atomic positions along $Q$, for the initial, free-carrier configuration and the final, carrier-trapped configuration. 
The PESs of the two configurations, aligned with the free-carrier energies, form the configuration coordinate diagram (CCD), on which the capture coefficient $C(T)$ is evaluated from the vibrational wavefunctions of the two curves and an electron--phonon matrix element~\cite{Alkauskas2014PRB,Alkauskas2021Nonrad}. 
$C(T)$ is controlled by the energy and position of the crossing of the two curves relative to the minimum of the free-carrier configuration~\cite{Henry1977PRB,Alkauskas2014PRB}, so the curves must be accurate near the crossing. 

Changes of the electronic state near the crossing have been mentioned in previous work only briefly. Kim \textit{et al.} recovered the localized branch of the DX center in GaAs with a $\Delta$ self-consistent field ($\Delta$SCF) approach, in which the occupations of chosen orbitals are fixed by hand so that the calculation converges to a state other than the lowest one~\cite{Gavnholt2008}, and noted some noise near the crossing~\cite{Kim2019}; Demchenko \textit{et al.} showed for Be$_\mathrm{Ga}$ in GaN that a deep polaronic acceptor coexists with a shallow effective-mass state~\cite{Demchenko2021}; and Shi \textit{et al.} restricted their fits to the points before a sudden change of the electronic structure~\cite{Shi2015PRB,Wickramaratne2018PRB,Shi2018PRB}. 
In each of these works the change was noted for one defect; what kinds of electronic crossover occur, why a given kind occurs, and how each can be recognized have not been discussed.

In this work we examine the crossover in four defects in sp-bonded semiconductors: the Si$_\mathrm{Ga}$ DX center in GaAs~\cite{Kim2019}, the P vacancy V$_\mathrm{P}$ in NaP~\cite{Kumagai2023PRXEnergy}, the trivacancy V$_3$ in Si~\cite{Pelenitsyn2024} and Be$_\mathrm{Ga}$ in GaN~\cite{Demchenko2021}. They include electron and hole capture and carrier-trapped configurations with even and odd numbers of electrons; defects with partly filled d or f shells are beyond the scope of this work. 
Section~\ref{sec:methods} explains why an electronic crossover accompanies every CCD crossing and gives the computational details. Section~\ref{sec:results} presents the crossover in each of the four defects. Section~\ref{sec:discussion} compares the CCD crossing, the KS level and the crossover, discusses what the crossover means for the physical capture process, and describes how the crossover is recognized and how the CCD is built. Section~\ref{sec:conclusions} summarizes the results.

\section{Theory and methods}\label{sec:methods}

\subsection{Configuration coordinate diagram and energy alignment}\label{sec:ccd}

The configuration coordinate is defined as
\begin{equation}
Q = \sqrt{\textstyle\sum_\alpha m_\alpha |\Delta \mathbf{R}_\alpha|^2},
\label{eq:Q}
\end{equation}
where $m_\alpha$ is the mass of atom $\alpha$ and $\Delta\mathbf{R}_\alpha$ its displacement between the relaxed structures of the two charge states; $\Delta Q$ denotes the total distance. Intermediate structures are generated by linear interpolation and extrapolation between the two relaxed structures, and the total energy of each charge state is calculated at every structure. %

To show both capture steps of a recombination cycle on one diagram, the curves are combined into a three-curve CCD~\cite{Alkauskas2014PRB}: in nonradiative recombination, after capturing one carrier the defect must capture a carrier of the opposite type to return to its initial charge state, and the third curve, the reference charge state plus an electron--hole pair, is the end point of this second capture. All three curves refer to the same number of electrons, so their energies can be compared directly.

With the valence-band maximum (VBM) as energy zero, the curve of the other charge state plus a free carrier is shifted by $\Delta E = E_\mathrm{g} - \varepsilon$ for electron capture and $\Delta E = \varepsilon$ for hole capture, and the reference curve plus an electron--hole pair by $E_\mathrm{g}$; the $\varepsilon(q/q-1)$ is the transition level.%
The band edges of the host unit cell should be used instead of those of the supercell, because a supercell sampled only at $\Gamma$ misses band edges that do not fold onto $\Gamma$.%
The alignment of each system is listed in Table~\ref{tab:systems}.
The alignment of Si$_\mathrm{Ga}$ in GaAs requires special care.
Si$_\mathrm{Ga}$ is a shallow donor in GaAs at ambient pressure and becomes a deep DX$^-$ center under a hydrostatic pressure of about 30~kbar or in Al$_x$Ga$_{1-x}$As~\cite{ChadiChang1988,Mizuta1985,Mooney1987}. 
We therefore apply 28~kbar, as in Ref.~\cite{Kim2019}, and place the DX$^-$ + h$^+$ minimum at $E_\mathrm{g} - E_\mathrm{d}$, where $E_\mathrm{d}$ = 0--0.23~eV is the donor binding energy, which depends on the AlAs mole fraction $x$ in Al$_x$Ga$_{1-x}$As~\cite{Mooney1987} and on the hydrostatic pressure~\cite{Calleja1988,Fujisawa1988,Fujisawa1989}. %

\subsection{An electronic crossover always accompanies the CCD crossing}\label{sec:switch}

Here we explain why an \emph{electronic crossover} always accompanies the CCD crossing, taking electron capture as the example; the free-carrier configuration is then D$^q$ + e$^-$ and the carrier-trapped configuration D$^{q-1}$.
The same reasoning applies to hole capture, with the VBM in place of the conduction-band minimum (CBM) and the empty level of the carrier in place of its occupied level. 

\emph{CCD crossing.} The PESs of the two configurations are $E(q,Q) + E_\CBM$ and $E(q-1,Q)$. They cross at $Q_\mathrm{c}$, where the two configurations have the same energy:
\begin{equation}
E(q-1,Q_\mathrm{c}) - E(q,Q_\mathrm{c}) = E_\CBM .
\label{eq:cross}
\end{equation}

\emph{KS level.} By Janak's theorem~\cite{Janak1978}, $\partial E/\partial f = \varepsilon_\mathrm{d}$, where $f$ is the occupation of the defect orbital and $\varepsilon_\mathrm{d}$ its KS level, so that
\begin{equation}
E(q-1, Q) - E(q, Q) = \int_0^1 \varepsilon_\mathrm{d}(f, Q)\,\mathrm{d}f \approx \varepsilon_\mathrm{d}(Q).
\label{eq:janak}
\end{equation}
The approximation holds when $\varepsilon_\mathrm{d}$ does not change as the orbital is filled, so that the empty level of charge state $q$ equals the occupied level of $q-1$. This is the case for the exact functional, whose energy is piecewise linear in the number of electrons (Perdew--Parr--Levy--Balduz)~\cite{Perdew1982}; it is the generalized Koopmans condition~\cite{LanyZunger2009}.%
Ideally, therefore, Eqs.~(\ref{eq:cross}) and (\ref{eq:janak}) give $\varepsilon_\mathrm{d}(Q_\mathrm{c}) = E_\CBM$: at the CCD crossing the KS level of the trapped carrier reaches the band edge.

\emph{Electronic crossover.} As $Q$ moves toward the minimum of the free-carrier configuration, the KS level of the trapped carrier moves toward the band edge and comes close in energy to other states: band-edge states, or other localized or shallow states. A self-consistent calculation follows the aufbau principle, that is, it fills the lowest available orbitals, and therefore returns the lowest state with the given number of electrons; with the band-edge state as the alternative,
\begin{equation}
E_\mathrm{DFT}(q-1, Q) \approx \min\big[E(q-1, Q),\; E(q, Q) + E_\CBM\big].
\label{eq:min}
\end{equation}
Once another state becomes lower in energy than the carrier-trapped state, the carrier moves into it; this change is the electronic crossover. Past the CCD crossing the band-edge state is always lower [Eq.~(\ref{eq:min})], so a crossover always accompanies the crossing. Which state becomes lower decides the kind of crossover, and where it does so decides whether the crossover occurs before, at or after the crossing.

\emph{Diabatic: curves of fixed electronic character.} The two PESs of a CCD come from two separate DFT calculations, one for each charge state, and the free carrier is added to one of them as the band-edge energy $E_\CBM$. Each curve keeps its electronic character along $Q$, with the carrier in the defect orbital or at the band edge; such curves of fixed electronic character are called \emph{diabatic}, and they can cross. The 1D-CC formalism is built on these diabatic curves~\cite{Alkauskas2014PRB}: capture is a transition between them induced by electron--phonon coupling, and the vibrational wavefunctions of each state extend beyond the crossing, so their overlaps require each curve on both sides of it. Past a crossover, however, the DFT points of the carrier-trapped charge state follow the lower state of Eq.~(\ref{eq:min}) and are no longer on its diabatic curve. The curve given directly by these self-consistent calculations, which follows the lower state, is called \emph{adiabatic}. %

\subsection{Computational details}\label{sec:comp}

Calculations were performed with the projector augmented-wave method~\cite{blochl1994projector,kresse1999ultrasoft} as implemented in the Vienna Ab initio Simulation Package (VASP)~\cite{PhysRevB.54.11169} (version 6.5.1). 
The Heyd--Scuseria--Ernzerhof (HSE) hybrid functional~\cite{heyd2003hybrid,heyd2006erratum} was used with a mixing parameter $\alpha$ of 0.28 for GaAs and 0.25 for NaP, Si and GaN, and with a screening parameter of 0.208~\AA$^{-1}$. For GaN a screening parameter of 0.161~\AA$^{-1}$ was adopted as in Ref.~\cite{Demchenko2021}; with this value the generalized Koopmans condition is fulfilled for the Mg$_\mathrm{Ga}$ acceptor~\cite{Demchenko2018PRB}, whose hole, like that of Be$_\mathrm{Ga}$, is localized on a neighbouring N atom.
The plane-wave cutoff was 520~eV for lattice relaxations and 400~eV for defect calculations. Input settings were generated with \textsc{vise}~\cite{PhysRevMaterials.5.123803}, which uses \emph{pymatgen}~\cite{Ong2013pymatgen} and \emph{spglib}~\cite{Togo2024spglib}, defect models and analysis were done with \textsc{pydefect}~\cite{PhysRevMaterials.5.123803}, and the CCDs were constructed with \textsc{pydefect\_ccd}~\cite{Kumagai2023PRB}, which follows the theory of Ref.~\cite{Alkauskas2014PRB} and builds on the code Nonrad~\cite{Alkauskas2021Nonrad}. Harmonic curves were fitted where the data are harmonic; anharmonic curves were fitted with splines, as in CarrierCapture.jl~\cite{Kim2020JOSS,Kim2019}, and for the noisy $\Delta$SCF points of the DX center a weighted smoothing spline was used. Where a branch had to be continued beyond the points in which the carrier keeps its electronic state, it was extrapolated from these points only: with a harmonic fit for V$_3$ and Be$_\mathrm{Ga}$, and for V$_\mathrm{P}$ with a straight line whose slope is the average slope of the last three such points. In the CCDs of Figs.~1--4, open symbols mark points that \textsc{pydefect\_ccd}~\cite{Kumagai2023PRB} flags as shallow, where more than 0.2 carriers occupy band-edge-like states~\cite{PhysRevMaterials.5.123803}; solid lines are fits, dashed lines are extrapolations, and crosses mark the crossings. Finite-size corrections followed the extended Freysoldt--Neugebauer--Van de Walle scheme~\cite{Freysoldt2009PRL,Kumagai2014PRB}, including its extension along the configuration coordinate~\cite{Kumagai2023PRB}; their importance for capture barriers was recently emphasized~\cite{Lee2026PRM}.

The defects were modelled in supercells of 216 atoms for GaAs ($3\times3\times3$ cubic, under a hydrostatic pressure of 28~kbar), 64 atoms for NaP, 216 atoms for Si and 300 atoms for GaN ($5\times5\times3$). The Brillouin zone was sampled at $\Gamma$ for GaAs, Si and GaN, and with a $2\times1\times2$ $k$-mesh for NaP.
 Spin polarization was included for all states. For states with an odd number of electrons the spin moment was fixed to 1~$\mu_\mathrm{B}$, the value for one unpaired carrier; without this constraint the smearing can spread the occupation over two nearly degenerate levels near the crossover and give a fractional moment.
Gaussian smearing of 0.01~eV was used at all points where the carrier level approaches a band edge, and 0.1~eV at points where the defect level is separated from the band edges and from other levels by a gap much larger than 0.1~eV, so that all occupations are integer and the energy does not depend on the smearing. Near the crossover two levels are often within 0.05~eV, and a larger smearing occupies both partly; with 0.1~eV this produced a spurious kink in the energy extrapolated to zero smearing for V$_3$ and a moment of zero instead of 1~$\mu_\mathrm{B}$ for Be$_\mathrm{Ga}$. 
$\Delta$SCF calculations were used only for DX$^-$ (Sec.~\ref{sec:A}). 
Orbital and spin densities are shown with an isosurface at 10\% of their maximum value in all figures.
\section{Results}\label{sec:results}

This section presents, for each defect, how the electronic state of the carrier changes along $Q$, how the change is identified, and the CCD and capture barrier that follow from the treatment chosen; the four systems are summarized in Table~\ref{tab:systems}. %

\begin{table}[tbp]
\centering
\caption{Four capture processes, distance $\Delta Q$ between the two minima, band gap $E_\mathrm{g}$, energy alignment, carrier-trapped state with its number of electrons, kind of crossover, treatment and capture barrier. Energies in eV.}
\label{tab:systems}
\scriptsize
\setlength{\tabcolsep}{3pt}
\renewcommand{\arraystretch}{1.15}
\begin{tabularx}{\textwidth}{>{\raggedright\arraybackslash}p{2.1cm}*{4}{>{\raggedright\arraybackslash}X}}
\toprule
 & Si$_\mathrm{Ga}$ in GaAs & V$_\mathrm{P}$ in NaP & V$_3$ in Si & Be$_\mathrm{Ga}$ in GaN \\
\midrule
Process & $d^0$ + e$^-$ $\to$ DX$^-$ & V$_\mathrm{P}^0$ + h$^+$ $\to$ V$_\mathrm{P}^+$ & V$_3^0$ + e$^-$ $\to$ V$_3^-$ & Be$^-$ + h$^+$ $\to$ Be$^0$ \\
$\Delta Q$ (amu$^{1/2}$\AA) & 8.11 & 8.02 & 1.99 & 2.77 \\
$E_\mathrm{g}$ (eV) & 1.79 & 1.56 & 1.15 & 3.35 \\
Alignment & $E_\mathrm{g} - E_\mathrm{d}$, $E_\mathrm{d}$ = 0--0.23 & $\varepsilon(+/0) - E_\VBM$ = 1.21 & $E_\CBM - \varepsilon(0/-)$ = $-0.002$ & $\varepsilon(0/-) - E_\VBM$ = 0.565 \\
Carrier-trapped state (number of electrons) & DX$^-$ (866, even) & V$_\mathrm{P}^+$ (186, even) & V$_3^-$ (853, odd) & Be$^0$ (2689, odd) \\
Crossover & from the localized DX orbital to a delocalized conduction-band-like state & from a spin-paired to a spin-polarized state as the bond stretches & from a localized orbital to an equivalent orbital & from a localized polaron to a shallow bound state \\
Treatment & spin restricted + $\Delta$SCF & straight line with the average slope of the last three points before the crossover, extrapolated & harmonic fit of the points with the electron on A & harmonic fit, extrapolated \\
Barrier (eV) & 0.14--0.33 ($E_\mathrm{d}$ = 0.23--0) & 0.024 & 0.036 & 0.021 \\
\bottomrule
\end{tabularx}
\end{table}

\subsection{$d^0$ + e$^-$ $\to$ DX$^-$ for Si$_\mathrm{Ga}$ in GaAs: crossover from the localized DX orbital to a delocalized conduction-band-like state}\label{sec:A}

\begin{figure}[tbp]
\centering
\includegraphics[width=\textwidth]{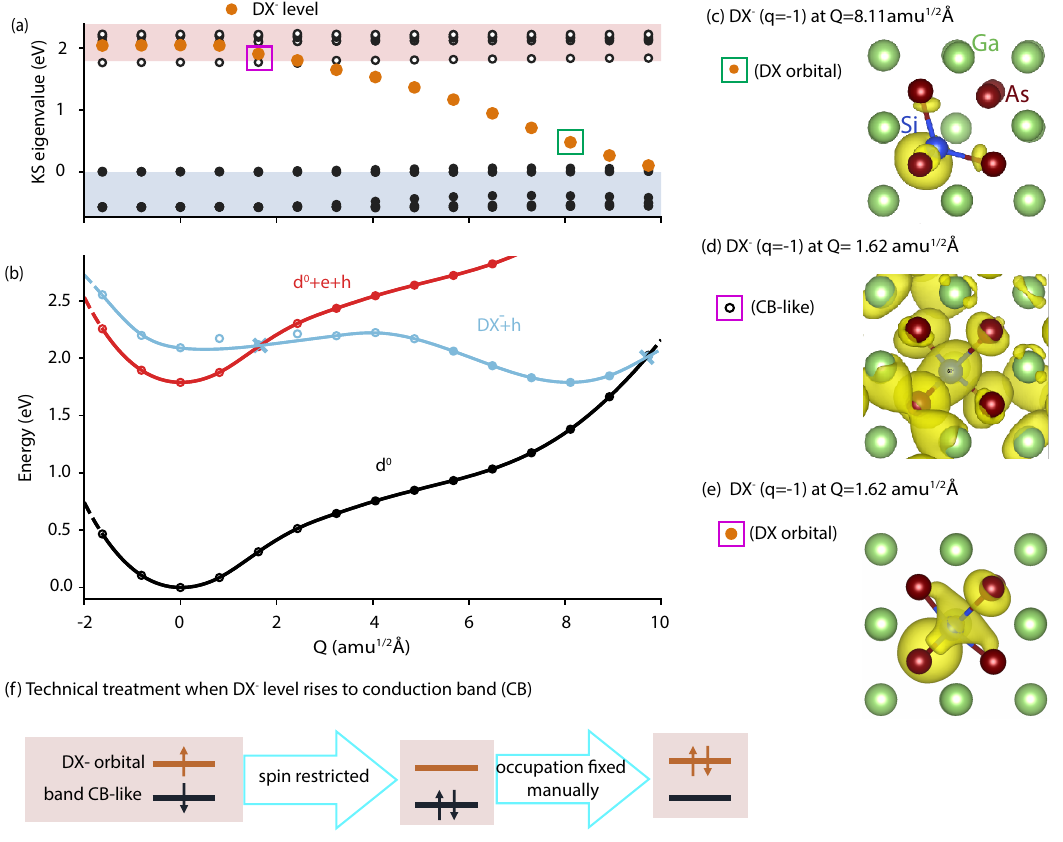}
\caption{Si$_\mathrm{Ga}$ DX center in GaAs. (a) KS levels of DX$^-$ (spin restricted). (b) Three-curve CCD for $E_\mathrm{d} = 0$. (c) DX orbital at the DX$^-$ minimum ($Q = 8.11$~amu$^{1/2}$\AA, green square in (a)). 
(d) Conduction-band-like orbital and (e) DX orbital at $Q = 1.62$~amu$^{1/2}$\AA\ (magenta square in (a)). (f) Occupations near the crossover with spin polarization (left), spin restriction (middle) and spin restriction plus $\Delta$SCF (right).}
\label{fig:A}
\end{figure}

At the DX$^-$ minimum both captured electrons occupy one orbital localized on the displaced Si atom (Fig.~\ref{fig:A}(c)). As $Q$ decreases from the DX$^-$ minimum ($Q = 8.11$~amu$^{1/2}$\AA) toward the $d^0$ structure ($Q = 0$), this level rises through the gap and enters the conduction band (Fig.~\ref{fig:A}(a)). 
Spin polarization is included in all calculations; for the DX center, however, it causes a problem.
DX$^-$ has an even number of electrons, and at its minimum both electrons are paired in one orbital. 
Below $Q \approx 3.6$~amu$^{1/2}$\AA, however, the spin-polarized solution breaks symmetry: the spin-up electron stays in the DX orbital %
while the spin-down electron occupies a conduction-band-like state (Fig.~\ref{fig:A}(f), left); because one spin is in a band, this solution is caused by the calculation (Sec.~\ref{sec:physical}). %
The solution is a spin-restricted calculation, which keeps both electrons in the same orbital (Fig.~\ref{fig:A}(f), middle). %
In the spin-restricted calculation, past the crossover, the two electrons occupy a band-like state (Fig.~\ref{fig:A}(d)) and leave the DX orbital empty (Fig.~\ref{fig:A}(f), middle), because the DX orbital is then higher in energy.
An aufbau calculation therefore gives $d^0$ + e$^-$ in the supercell and cannot describe the DX$^-$ branch. 
At these points the DX orbital%
mixes slightly with the band-edge states but remains strongly localized around the Si atom (Fig.~\ref{fig:A}(e)). 
It can therefore be followed by
$\Delta$SCF~\cite{Gavnholt2008,Kim2019}: starting from the adiabatic wavefunction at the same structure, the two electrons are placed by hand in the DX band, although it is higher in energy than the conduction-band-like band (Fig.~\ref{fig:A}(f), right). 
Because constrained-occupation calculations can converge to a state other than the intended one~\cite{Turiansky2025PRB}, the density of the occupied orbital was checked at every $\Delta$SCF point.
With this treatment the electron capture barrier decreases from 0.33 to 0.14~eV as $E_\mathrm{d}$ increases from 0 to 0.23~eV, while the emission barrier is 0.33--0.37~eV, compared with 0.45~eV of Kim \textit{et al.}~\cite{Kim2019}. 

\subsection{V$_\mathrm{P}^0$ + h$^+$ $\to$ V$_\mathrm{P}^+$ for V$_\mathrm{P}$ in NaP: crossover from a spin-paired to a spin-polarized state as the bond stretches}\label{sec:B}

\begin{figure}[tbp]
\centering
\includegraphics[width=\textwidth]{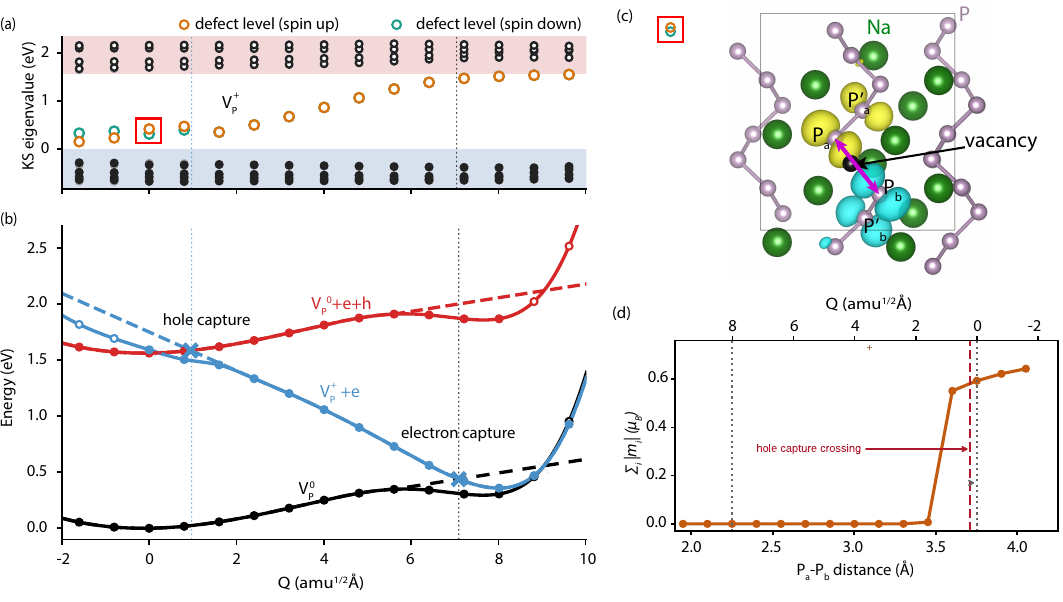}
\caption{V$_\mathrm{P}$ in NaP. (a) KS levels of V$_\mathrm{P}^+$. (b) Three-curve CCD. (c) Spin density of V$_\mathrm{P}^+$ at the V$_\mathrm{P}^0$ structure, next to the hole capture crossing (yellow: spin up, cyan: spin down); the vacancy site is marked by a black circle. (d) Sum of the local moments of V$_\mathrm{P}^+$ versus the P$_\mathrm{a}$--P$_\mathrm{b}$ distance.}
\label{fig:B}
\end{figure}

In hole capture (V$_\mathrm{P}^0$ + h$^+$ $\to$ V$_\mathrm{P}^+$) the carrier-trapped configuration is V$_\mathrm{P}^+$, with an even number of electrons (186). 
In V$_\mathrm{P}^+$ the two P atoms adjacent to the vacancy, P$_\mathrm{a}$ and P$_\mathrm{b}$, form a new bond of 2.250~\AA, which closes the vacancy~\cite{Kumagai2023PRXEnergy}. 
As $Q$ decreases from the V$_\mathrm{P}^+$ minimum ($Q = 8.02$~amu$^{1/2}$\AA) to the V$_\mathrm{P}^0$ structure ($Q = 0$), this bond stretches (Fig.~\ref{fig:B}(d)).

The sum of the local moments is essentially zero for $Q \ge 1.60$~amu$^{1/2}$\AA\ and 0.55--0.64~$\mu_\mathrm{B}$ for $Q \le 0.80$~amu$^{1/2}$\AA\ (Fig.~\ref{fig:B}(d)), while the total moment stays zero.%
The moments sit mainly on P$_\mathrm{a}$ and P$_\mathrm{b}$, with opposite signs, and on one further P atom next to each (Fig.~\ref{fig:B}(c)). This is an open-shell singlet, a state with two unpaired electrons of opposite spin and zero total spin, the same physics as the dissociation of H$_2$~\cite{Noodleman1981}.%
Unlike the DX case both singly occupied parts stay on the defect, so the unpairing is physical: V$_\mathrm{P}^+$ changes to a different electronic state.%
The points with $Q \le 0.80$~amu$^{1/2}$\AA, where the spins are unpaired, therefore do not belong to the spin-paired carrier-trapped curve, and the V$_\mathrm{P}^+$ curve is extrapolated along a straight line to $Q \le 2.41$~amu$^{1/2}$\AA, with a slope equal to the average slope of the last three points before the crossover (Sec.~\ref{sec:comp}). The extrapolated curve crosses V$_\mathrm{P}^0$ + e$^-$ + h$^+$ at $Q = 0.95$~amu$^{1/2}$\AA%
gives a hole capture barrier of 0.024~eV. 

Figure~\ref{fig:B}(b) also shows the extrapolated V$_\mathrm{P}^0$ curve and its crossing with V$_\mathrm{P}^+$ + e$^-$ for electron capture. There the electron of V$_\mathrm{P}^0$ moves from its localized orbital into a delocalized state as its level approaches the conduction band; because this crossover is simple and direct, it is not discussed further.

\subsection{V$_3^0$ + e$^-$ $\to$ V$_3^-$ for the trivacancy in Si: crossover from a localized orbital to an equivalent orbital}\label{sec:C}

\begin{figure}[tbp]
\centering
\includegraphics[width=\textwidth]{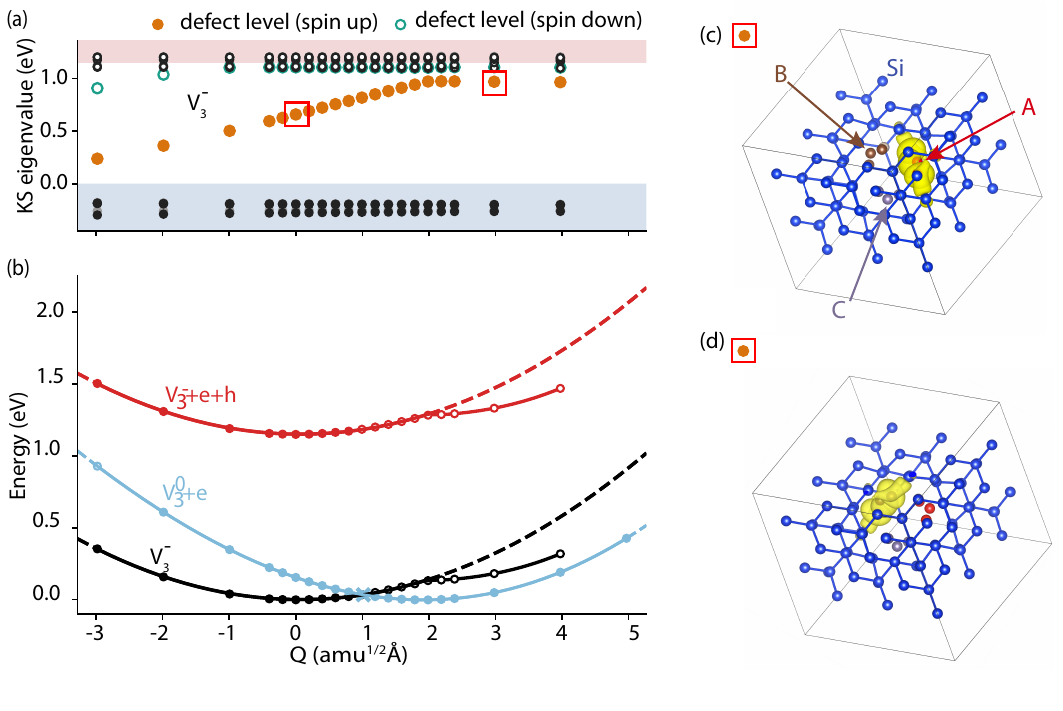}
\caption{Trivacancy V$_3$ in Si. (a) KS levels of V$_3^-$. (b) Three-curve CCD. (c, d) Orbital of the captured electron on group A at the V$_3^-$ minimum and on group B past the V$_3^0$ structure.}
\label{fig:C}
\end{figure}

V$_3$ adopts the fourfold-coordinated (FFC) configuration~\cite{Markevich2009}, in which every Si atom keeps four bonds, some of them strongly strained (up to 2.64~\AA, compared with 2.35~\AA\ in bulk Si). Nine Si atoms around the defect form three equivalent groups, A, B and C (red, brown and grey atoms in Fig.~\ref{fig:C}(c, d)), and each group carries one localized orbital.

The three groups are equivalent at the V$_3^0$ structure. Capturing an electron distorts one group, A, lengthening its longest bond from 2.64 to 2.72~\AA, which lowers its level (by 0.24~eV from the V$_3^0$ structure, $Q = 1.99$~amu$^{1/2}$\AA, to the V$_3^-$ structure, $Q = 0$) and localizes the electron on it (Fig.~\ref{fig:C}(c)). Between $Q$ = 1.99 and 2.19~amu$^{1/2}$\AA, beyond the V$_3^0$ structure, the electron of V$_3^-$ jumps to the equivalent orbital on B (Fig.~\ref{fig:C}(d)), because there the level of the B orbital is lower in energy than both that of A and the conduction-band edge: at $Q = 2.19$~amu$^{1/2}$\AA\ the occupied B level lies 0.15~eV below the empty A level and 0.21~eV below the lowest delocalized state of the supercell. 
The orbital is equally localized before and after the jump, so the electron does not delocalize; it only changes place.%
Symmetry-equivalent configurations were also found to control capture at substitutional Pt in Si, where the choice between equivalent Jahn--Teller distortions changes the capture barrier~\cite{Dai2026JPCL}. %
Here the transition level is $\varepsilon(0/-)$ = 1.152~eV, and the energy difference between the two minima is $\Delta E = -0.002$~eV. The crossing lies at $Q \approx 1.0$~amu$^{1/2}$\AA, before the switch, inside the region where the electron is on A, and is read directly from a harmonic fit of these points, giving a barrier of 0.036~eV. %

\subsection{Be$^-$ + h$^+$ $\to$ Be$^0$ for Be$_\mathrm{Ga}$ in GaN: crossover from a localized polaron to a shallow bound state}\label{sec:D}

\begin{figure}[tbp]
\centering
\includegraphics[width=\textwidth]{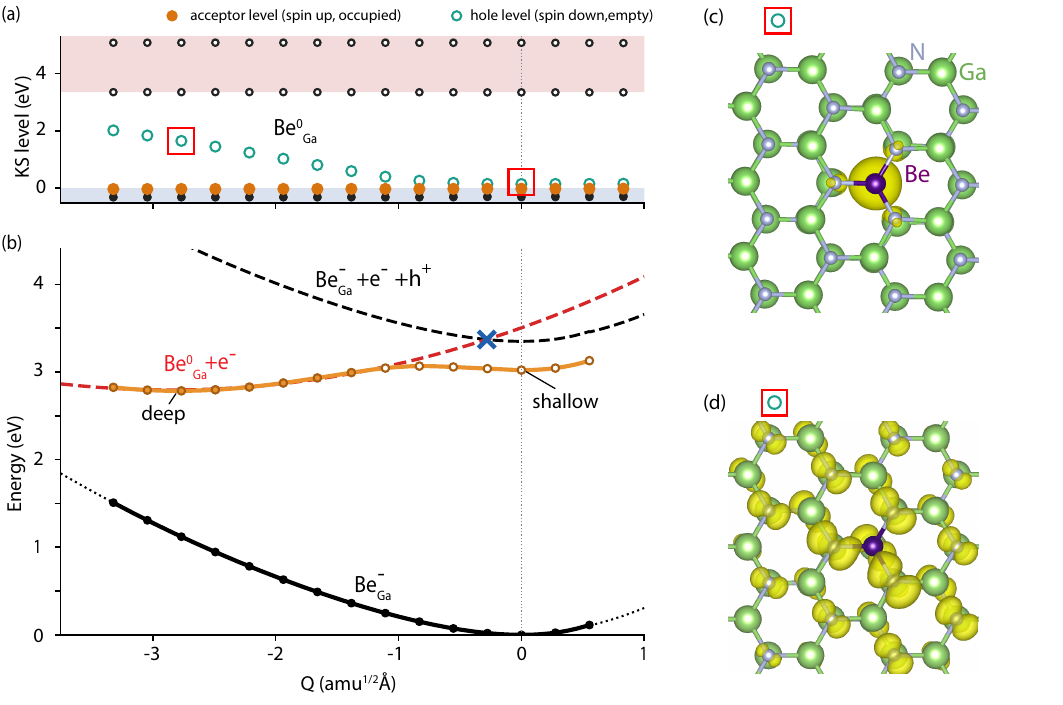}
\caption{Be$_\mathrm{Ga}$ in GaN. $Q = 0$ at the Be$^-$ minimum, as in Ref.~\cite{Demchenko2021}. (a) KS levels of Be$^0$: acceptor level (spin up, occupied) and hole level (spin down, empty). (b) Three-curve CCD. Orange: adiabatic Be$^0$ + e$^-$ curve; red dashed: extrapolated deep branch; black dashed: Be$^-$ + e$^-$ + h$^+$. (c) Hole orbital (empty orbital of Be$^0$) at the polaron minimum. (d) Hole orbital in the relaxed shallow state.}
\label{fig:D}
\end{figure}

In Be$^0$ the hole forms a small polaron: it is trapped on one N atom whose bond to Be is stretched to 2.62~\AA\ (the other three Be--N bonds are 1.71~\AA), with a moment of 0.53~$\mu_\mathrm{B}$ on that N (Fig.~\ref{fig:D}(c)). With the corrected energies, $\varepsilon(0/-)$ lies 0.565~eV above the VBM, in agreement with 0.58~eV of Ref.~\cite{Demchenko2021}. As $Q$ increases from the polaron minimum ($Q = -2.77$~amu$^{1/2}$\AA) to the Be$^-$ structure ($Q = 0$), the bond shortens and the trap becomes shallower. The empty hole level moves from 1.65~eV above the VBM down to 0.15~eV above it and stays there for $Q \ge -0.28$~amu$^{1/2}$\AA, and the local moment on the polaron N, which measures how much of the hole remains on it, decreases continuously from 0.54 to 0.02~$\mu_\mathrm{B}$: the hole spreads from one N atom into a shallow acceptor state (Fig.~\ref{fig:D}(d)). %
Unlike the DX orbital, the polaron orbital does not survive as a separate band past the crossover. At $Q = -0.28$~amu$^{1/2}$\AA no band remains localized on the polaron N, so no orbital is left whose occupation could be constrained. 
The localization decreases gradually along $Q$, and the polaron mixes with valence-band states; past the crossover the carrier-trapped curve therefore corresponds to a delocalized, shallow state.%
The shallow state is also a local minimum of the adiabatic Be$^0$ curve and opens a two-step capture path~\cite{Kavanagh2022Faraday}.

The crossing of the Be$^0$ + e$^-$ deep branch with the Be$^-$ + e$^-$ + h$^+$ lies at $Q \approx -0.28$~amu$^{1/2}$\AA, where the hole has already spread out, so the deep branch near the crossing must be extrapolated from the points where the polaron is intact. A harmonic fit of the points with $Q \le -1.11$~amu$^{1/2}$\AA, extrapolated to larger $Q$, gives a barrier of 0.021~eV, an upper limit because the deep branch softens with $Q$, and an almost barrierless hole capture, consistent with Ref.~\cite{Demchenko2021}. The adiabatic curve itself never crosses Be$^-$ + e$^-$ + h$^+$: past the crossover the DFT points belong to the shallow state, whose curve stays about 0.33~eV below Be$^-$ + e$^-$ + h$^+$ and runs almost parallel to it. Without recognizing the crossover, no crossing would be found in the DFT data.

\section{Discussion}\label{sec:discussion}

\subsection{CCD crossing, KS level of the trapped carrier reaching the band edge, and electronic crossover}\label{sec:crossvs}

Three events near the crossing must be distinguished. (i) The \emph{CCD crossing} is the point where the two curves, built from corrected total energies, have the same energy; it sets the capture barrier. (ii) The \emph{KS level reaching the band edge} is the point where the KS level of the trapped carrier, as shown in Figs.~1--4, reaches the band edge. (iii) The \emph{electronic crossover} is the point where the carrier-trapped state changes its electronic character.%
In the simplest case the three occur at the same $Q$: by Eq.~(\ref{eq:janak}) the level of the carrier reaches the band edge at the crossing, and the carrier moves into the band there. In none of the four defects do all three occur at the same $Q$.

Event (ii) can differ from the crossing (i) for two reasons that do not involve the crossover. First, the KS levels carry no finite-size correction, whereas the total energies do~\cite{Chen2013PRB}. Second, the energy is not exactly linear in the occupation~\cite{Perdew1982}, so the level of an orbital shifts as the orbital is filled; a single mixing parameter, chosen for the band gap, cannot make the functional linear for every localized state. 
An estimate of%
this second contribution is obtained by applying Eq.~(\ref{eq:janak}) to the two charge states at the same structure: the KS level of the carrier is compared with the total-energy difference $\Delta E_\mathrm{tot} = E(q-1,Q) - E(q,Q)$ without finite-size correction, which the KS level would equal if the energy were linear in the occupation. The difference is 0.08--0.22~eV in the four defects, with the occupied level below and the empty level above $\Delta E_\mathrm{tot}$. In a charged supercell part of this non-linearity comes from the electrostatic interaction with the periodic images, which is quadratic in the charge. Neither reason affects the crossing, which is read from the corrected total energies.

The KS levels are nevertheless shown as calculated, because a finite-size correction would shift the localized level but not the band states of the same calculation, and would show an order of levels that the calculation never had.

In the DX center, (ii) and (iii) occur at the same $Q$ ($\approx 2.7$~amu$^{1/2}$\AA) but at larger $Q$ than (i) ($\approx 1.7$~amu$^{1/2}$\AA\ for $E_\mathrm{d} = 0$), because DX$^-$ + h$^+$ is placed at $E_\mathrm{g} - E_\mathrm{d}$ (Sec.~\ref{sec:ccd}); at the DX$^-$ minimum the non-linearity is 0.16~eV. In V$_\mathrm{P}$ and Be$_\mathrm{Ga}$ the crossover sets in around or before the crossing, and the KS level does not reach the band edge; the finite-size correction is negligible for V$_\mathrm{P}^+$ and absent for Be$^0$, and the non-linearity is 0.21 and 0.22~eV. In V$_3$ the crossing comes first, and at the crossing the occupied level lies 0.33~eV below the CBM: 0.26~eV is the missing finite-size correction of V$_3^-$ and 0.08~eV the non-linearity.

The four defects thus show that the crossover can take different forms.%
Other forms, not treated in this work, are known or expected, such as changes of the spin multiplet that require multi-determinant methods, relaxation paths that leave the one-dimensional line and require a two-dimensional CCD, changes of the vibrational modes between the two charge states~\cite{Zhou2025PRB}, and capture through an excited defect state.

\subsection{Physical electronic crossovers and electronic changes caused by the calculation setup}\label{sec:physical}

At a fixed structure the crossover reflects a real change of the lowest electronic state with the given number of electrons. 
The forms of crossover found in this work have a physical origin: the move of the carriers from a localized to a delocalized state (DX$^-$), the dissociation of a stretched bond (V$_\mathrm{P}$), the presence of symmetry-equivalent orbitals (V$_3$), and the competition between a small polaron and a shallow effective-mass state (Be$_\mathrm{Ga}$).%
A change of the electronic structure in a calculation is, however, not always physical; it can also be produced by the calculation itself.
An example is the spin breaking of DX$^-$, in which the spin-polarized calculation places one electron in the DX band and the other in a conduction-band-like band. 
Whether such a spin breaking is physical is decided by where the two unpaired electrons go%
In DX$^-$ one electron enters a band-like state spread over the whole supercell. We attribute this spin breaking to the finite supercell: the exchange interaction of such a band-like orbital with the localized electron would vanish in an infinite crystal. A spin-restricted calculation is therefore used (Sec.~\ref{sec:A}).
In V$_\mathrm{P}$, in contrast, the two unpaired electrons go to two different P atoms of the defect rather than to two different bands, and the spin-restricted calculation, which keeps the electrons paired, is up to 0.14~eV higher in energy; this unpairing is physical (Sec.~\ref{sec:B}).

\subsection{Recognizing the crossover and choosing the treatment}

To recognize the kind of crossover and the point where it begins, we check for each carrier-trapped configuration the KS eigenvalue of the carrier, whether the number of electrons is even or odd, %
the orbital and spin densities, the local magnetic moments and, for an even number of electrons whose two spin channels differ, where the two unpaired electrons go (Sec.~\ref{sec:physical}). %
Once the point where the crossover begins is known, the crossing is located on the CCD as follows.
If the crossing lies within the points of one state, it is read directly from these points (as in case of V$_3$). 
If the missing part of the curve is short and smooth, the carrier-trapped branch is extrapolated from the points before the crossover and checked with several fits (V$_\mathrm{P}$, Be$_\mathrm{Ga}$). 
If the missing part is long or anharmonic, a treatment that follows the carrier-trapped state past the crossover should be considered; if none applies, the uncertainty of the extrapolation has to be accepted.
Two such treatments are used in this work, both for the DX center.
The first is a spin-restricted calculation, which can be used only when the carrier-trapped configuration has an even number of electrons and only when the spin breaking is not physical, that is, when it is caused by the calculation (Sec.~\ref{sec:physical}).
The second is $\Delta$SCF, in which the occupation is fixed by hand when the carrier leaves its orbital for a band-like state; it can be used only when the orbital of the carrier-trapped configuration stays localized and does not mix strongly with the band edge, as for DX$^-$ but not for Be$_\mathrm{Ga}$.

\section{Conclusions}\label{sec:conclusions}
We have examined what happens to the electronic state of the captured carrier near the crossing of first-principles configuration coordinate diagrams for four defects in sp-bonded semiconductors. In all four an electronic crossover accompanies the crossing, but the carrier goes to a different place in each: from the localized DX orbital to a conduction-band-like state (Si$_\mathrm{Ga}$ in GaAs), from a spin-paired to a spin-polarized state of a stretched bond (V$_\mathrm{P}$ in NaP), to an equivalent orbital (V$_3$ in Si), and from a small polaron to a shallow bound state (Be$_\mathrm{Ga}$ in GaN). The crossover can occur before, at or after the CCD crossing, and the KS level of the carrier does not in general reach the band edge at the crossing, so the KS level alone cannot locate the crossing. Following the KS levels, orbital and spin densities and local moments at every CCD point shows where the crossover begins and which DFT points belong to the carrier-trapped curve; the crossing can then be read directly, extrapolated, or obtained with a spin-restricted or $\Delta$SCF calculation. Other kinds of crossover, such as changes of the spin multiplet or relaxation paths that leave the one-dimensional line, will require methods beyond those used here.

\ack{The author thanks Yu Kumagai and Shin Kiyohara for useful discussions. Calculations were conducted using the MASAMUNE-IMR supercomputer.}

\funding{This work was supported by JSPS KAKENHI Grant Number 26K17630.}

\roles{Thi Ngoc Huyen Vu performed all calculations and analysis and wrote the manuscript.}

\data{The input files of all DFT calculations and the data of the configuration coordinate diagrams will be made openly available upon publication.}

\bibliographystyle{unsrtnat}
\bibliography{ccd_crossover}

\end{document}